%% file: main.tex
\documentclass[aps,prl,reprint,superscriptaddress,longbibliography,floatfix]{revtex4-2}
\usepackage{amsmath,amssymb,bm,graphicx,booktabs}
\usepackage{xcolor}

\usepackage[colorlinks=true,citecolor=blue,linkcolor=blue,urlcolor=blue]{hyperref}
\newcommand{\ub}{\bar u}
\input{generated/values}
\newcommand{\DL}{\boldsymbol{\Delta}_{\mathrm L}}
\newcommand{\DT}{\boldsymbol{\Delta}_{\mathrm T}}
\newcommand{\M}{\mathcal M}
\newcommand{\dd}{\mathrm d}
\newcommand{\ee}{\mathrm e}
\newcommand{\ii}{\mathrm i}

\begin{document}

\title{From Instanton Fluctuations to High-Order Perturbation Theory in Three Dimensions}

\author{Paolo~Ribeca}
\thanks{These authors contributed equally to this work.}
\affiliation{Biomathematics and Statistics Scotland, Edinburgh, United Kingdom}
\affiliation{UK Health Security Agency, London, United Kingdom}

\author{Ludovico~T.~Giorgini}
\thanks{These authors contributed equally to this work.}
\affiliation{Department of Mathematics, Massachusetts Institute of Technology, Cambridge, Massachusetts 02139, USA}

\author{Ulrich~D.~Jentschura}
\affiliation{Department of Physics, Missouri University of Science and Technology, Rolla, Missouri 65409, USA}
\author{Enrico~M.~Malatesta}
\affiliation{Department of Computing Sciences, Bocconi University, 20136 Milan, Italy}
\affiliation{Bocconi Institute for Data Science and Analytics (BIDSA), Bocconi University, 20136 Milan, Italy}

\author{Tommaso~Rizzo}
\affiliation{Institute of Complex Systems (ISC), CNR, Rome unit, 00185 Rome, Italy}
\affiliation{Dipartimento di Fisica, Sapienza Universit\`a di Roma, 00185 Rome, Italy}

\author{Giorgio~Parisi}
\affiliation{International Research Center of Complexity Sciences, Hangzhou International Innovation Institute, Beihang University, Hangzhou 311115, China}
\affiliation{Dipartimento di Fisica, Sapienza Universit\`a di Roma, 00185 Rome, Italy}
\affiliation{Istituto Nazionale di Fisica Nucleare, Sezione di Roma I, 00185 Rome, Italy}
\affiliation{Institute of Nanotechnology (NANOTEC), CNR, Rome unit, 00185 Rome, Italy}

\author{Jean~\mbox{Zinn-Justin}}
\affiliation{IRFU/CEA, Paris-Saclay, 91191 Gif-sur-Yvette Cedex, France}

\date{December 14, 2026}

\begin{abstract}
We report the first four corrections to the large-order behavior of the $\beta$ function and the anomalous
dimensions $\eta$ and $\eta_{\phi^2}$ of the three-dimensional $N$-vector model, from a five-loop expansion around the
instanton. With them, the ten-loop coefficient of $\beta$ is reproduced to within $\ltWithinPct\%$ for $N=0$ to $3$,
while the first alone misses it by more than $\ltFirstMissPct\%$. Using the known perturbative orders, we predict
the eleven-loop coefficient of the $\beta$ function with a relative uncertainty of $\ltPredRelLow$ to
$\ltPredRelHigh$. We find that the coefficients approach their leading asymptotic form nonmonotonically, their ratio
to it growing up to orders \ltMaxKLow\ to \ltMaxKHigh, depending on $N$.
\end{abstract}
\maketitle

\textit{Introduction}---Perturbative series in quantum field theory diverge: their coefficients grow factorially with the
order~\cite{BenderWu1969,BenderWu1973,Lipatov1977,Brezin1977}. The growth is governed by an instanton, a saddle
point of the action at negative coupling~\cite{Lipatov1977,Brezin1977,Brezin1977II,Parisi1977}, which fixes the
leading large-order behavior of the coefficients. This information underlies the resummations that turn the series
of the three-dimensional $N$-vector model into critical
exponents~\cite{BrezinParisi1978,LeGuillou1977,LeGuillou1980,Guida1998}. Corrections to the leading behavior
require the fluctuations around the instanton beyond the Gaussian approximation. These corrections are known to high orders for
anharmonic oscillators~\cite{BenderWu1973,ZJ2004,JZJ2009,JZJ2011}. In field theory the first one, a two-loop
effect, is known for the $\beta$ function of the massless $O(N)$ theory~\cite{Kubyshin1983}, for the vacuum energy in
two and three dimensions~\cite{Malatesta2017}, revisited in Ref.~\cite{RibecaLong}, and for the correlation functions of the one-dimensional model, the
$O(N)$ anharmonic oscillator~\cite{Giorgini2020,Giorgini2022}; see also
Refs.~\cite{Suslov2000,LobaskinSuslov2004,KomarovaNalimov2001}.

How fast the asymptotic regime is reached can be asked of any $\phi^4$ field theory, and answered where two things
are available: long perturbative series, and the corrections to their leading large-order behavior. We consider the
three-dimensional $N$-vector model~\cite{Stanley1968}, which describes the Ising, $XY$ and Heisenberg
universality classes for $N=1$, 2, 3 and polymers for $N\to0$~\cite{deGennes1972}. Its renormalization-group (RG) functions in the massive zero-momentum
scheme~\cite{Parisi1973a,Parisi1973b}, first computed to high order by Nickel and collaborators~\cite{Baker1976,Baker1978} and extended
since~\cite{GuidaRibeca2006,Phi4tools}, are now known to ten loops~\cite{RibecaTenLoop}: to the power 11 of the
coupling for $\beta$ and to the power 10 for the two anomalous dimensions. Series of the same length exist for other $\phi^4$
models~\cite{RibecaTenLoop}, to which the expansion around the instanton used here can be applied.

In this Letter we report the first four corrections to the large-order behavior of these functions, for $N=0$ to
$3$, computed by expanding around the instanton to five loops~\cite{RibecaLong}. With them the asymptotic formula reproduces the highest known
coefficient of $\beta$ to within $\ltWithinPct\%$ of its leading estimate, whereas the first correction alone misses it by more
than $\ltFirstMissPct\%$. Joining the known coefficients to the asymptotic form then shows that the known orders are not yet
asymptotic: the ratio of the coefficients of $\beta$ to their leading estimate is predicted to keep growing up to
orders \ltMaxKLow\ to \ltMaxKHigh, depending on $N$, before it approaches its limit; a first version of this continuation appeared
in Ref.~\cite{RibecaTenLoop}. The derivation, the numerical methods and the checks of each stage will be given in a
longer paper~\cite{RibecaLong}; the programs and the data are
public~\cite{ReBarRepo}.

\textit{Model and RG functions}---We consider the three-dimensional $N$-component $\phi^4$ field theory with action
\begin{equation}
S[\boldsymbol\phi]=\int\dd^3 x\,
\left[\frac12(\vec\nabla\boldsymbol\phi)^2+
\frac{m_0^2}{2}\boldsymbol\phi^2+
\frac{g_0}{4!}(\boldsymbol\phi^2)^2\right],\label{eq:action}
\end{equation}
where $m_0$ and $g_0$ denote the bare mass and coupling, respectively.
We follow the conventions adopted in the perturbative
calculations of Refs.~\cite{Baker1978,GuidaRibeca2006,RibecaTenLoop}:
bold lowercase symbols denote vectors in the $N$-dimensional internal
space, while arrows indicate spatial vectors.
We employ the massive zero-momentum renormalization
scheme~\cite{Parisi1980}, in which the renormalized mass $m$,
the field renormalization, and the renormalized coupling $g_R$
are fixed by normalization conditions on the two- and four-point
vertex functions at zero momentum (see End Matter). With $\ub=(N+8)g_R/(48\pi)$, the RG functions are
\begin{equation}
\beta(\ub)=m\frac{\partial \ub}{\partial m}\bigg|_{g_0}=-\ub+\ub^2+\cdots,\label{eq:coupling}
\end{equation}
and the anomalous dimensions $\eta(\ub)$ of the field and $\eta_{\phi^2}(\ub)$ of the $\phi^2$ insertion; at the
zero $\ub_\star$ of $\beta$ they give the critical exponents:
\begin{equation}
\begin{gathered}
\omega=\beta'(\ub_\star), \qquad \eta=\eta(\ub_\star), \\
\nu^{-1}=2-\eta(\ub_\star)+\eta_{\phi^2}(\ub_\star).
\end{gathered}
\end{equation}

\textit{Large orders and the instanton}---Each RG function is computed as a power series,
$f(\ub)=\sum_kf_k\ub^k$ for $f=\beta$, $\eta$ and $\eta_{\phi^2}$. The order $k$ counts powers of the coupling:
$k=11$ for $\beta$ and $k=10$ for the anomalous dimensions both correspond to ten loops. Because of a dispersion
relation (End Matter), the coefficients $f_k$ at large $k$ are determined by the imaginary part of $f$ at small negative
values of the coupling. There the quartic potential is unstable~\cite{Dyson1952}, and the imaginary part is dominated by the instanton, a space-dependent saddle point of the action~\cite{Lipatov1977,Brezin1977,Brezin1977II,Parisi1977, zinn2021quantum}. In units of the mass, and with
$s=-g_0/6>0$, the saddle point is $\boldsymbol\phi_{\rm cl}=\boldsymbol n\,\Phi/\sqrt{s}$, with $\boldsymbol n^2=1$, where $\Phi$ is the positive, radially symmetric solution of~\cite{Giorgini2024}
\begin{equation}
\begin{gathered}
-\vec\nabla^2\Phi+\Phi-\Phi^3=0,\\
A=s S[\boldsymbol\phi_{\rm cl}]=\frac14\int\dd^3 x\,\Phi^4=\ltAction .
\end{gathered}\label{eq:instanton}
\end{equation}
Expanding around this saddle point, the imaginary part of each RG function is $\ee^{-A/s}$ times a power of $s$ and a series in $s$, generated by the fluctuations around the instanton. This expansion is in the bare coupling, and it is expressed in the renormalized one through their perturbative relation, $\ub=-(N+8)s/(8\pi)+O(s^2)$, whose first term turns the exponential into $\ee^{-1/(a|\ub|)}$, with $a=8\pi/[(N+8)A]$; its higher terms, which also sit in the exponent, shift every correction by amounts comparable to those of the fluctuation integrals~\cite{RibecaLong}. Through the dispersion relation, each further power of the coupling gives one further power of $1/k$, and the coefficients behave at large $k$ as
\begin{equation}
f_k\simeq f_k^{\rm lead}\left[1+\frac{d_1}{k}+\frac{d_2}{k^2}+\frac{d_3}{k^3}+\frac{d_4}{k^4}+\cdots\right],
\label{eq:ratio}
\end{equation}
with the leading estimate $f_k^{\rm lead}=c_f(-a)^k\Gamma(k+b_f+1)$. Here $b_\beta=b_{\eta_{\phi^2}}=3+N/2$ and
$b_\eta=2+N/2$, and the amplitudes $c_f$ contain the determinants of the Gaussian
fluctuations~\cite{BrezinParisi1978,RibecaLong} (End Matter). The correction $d_j$ comes from the term of relative
order $s^j$, which requires $j+1$ loops around the instanton: $d_1$ is a two-loop quantity and $d_4$ a five-loop
one. The number of loops around the instanton is thus distinct from the perturbative order $k$. We drop the label
$f$ of $b$ and of the $d_j$ where no confusion arises, and denote by $r_k=f_k/f_k^{\rm lead}$ the ratio of a
coefficient to its leading estimate.

\textit{Fluctuations around the instanton}---Writing
$\boldsymbol\phi=\boldsymbol n[\Phi/\sqrt{s}+\ell]+\boldsymbol\tau$, with
$\boldsymbol n\cdot\boldsymbol\tau=0$, the longitudinal and transverse fluctuations $\ell$ and $\boldsymbol\tau$
have the operators $\M_{\rm L}=-\vec\nabla^2+1-3\Phi^2$ and $\M_{\rm T}=-\vec\nabla^2+1-\Phi^2$. Their zero modes,
$\partial_\mu\Phi$ for $\M_{\rm L}$ and $\Phi$ for $\M_{\rm T}$, are the translations and the rotations of the
instanton: its position and its orientation $\boldsymbol n$ are therefore collective coordinates, and the
Jacobian of the change of variables is expanded together with the action. The inverses of $\M_{\rm L}$ and
$\M_{\rm T}$ outside the zero modes are the propagators $\DL$ and $\DT$; $\M_{\rm L}$ also has one negative mode,
the unstable direction that makes the contribution of the instanton imaginary.

\begin{figure}[t]
 \includegraphics[width=\columnwidth]{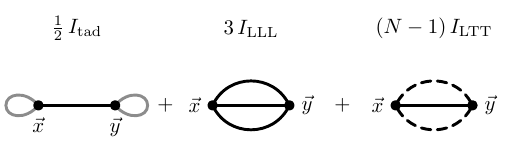}
\caption{The three Wick contractions of $\langle\mathcal V_3^2\rangle_0/2$,
 Eq.~\eqref{eq:diagrams}. Solid and dashed lines are $\DL$ and $\DT$; filled points, at $\vec x$ and $\vec y$,
 carry $\Phi$; a gray loop is $\mathcal T$, the propagators from a point to itself.}
 \label{fig:diagrams}
\end{figure}

The fluctuations interact through a quartic vertex and the cubic
vertex $\mathcal V_3=\int\dd^3 x\,\Phi\ell(\ell^2+\boldsymbol\tau^2)$, which carries a factor $\sqrt s$. At two
loops the cubic vertex contributes to the vacuum part of the expansion (Fig.~\ref{fig:diagrams})
\begin{equation}
 \frac12\langle\mathcal V_3^2\rangle_0
 =\frac12 I_{\rm tad}+3I_{\rm LLL}+(N-1)I_{\rm LTT},\label{eq:diagrams}
\end{equation}
where $\langle\cdots\rangle_0$ is the average over the Gaussian fluctuations,
\begin{align}
 I_{\rm LLL}&= \int\dd^3 x\,\dd^3 y \; \Phi(\vec x)
 [\DL(\vec x,\vec y)]^3\Phi(\vec y),\nonumber\\
 I_{\rm LTT}&= \int\dd^3 x\,\dd^3 y \; \Phi(\vec x)\DL(\vec x,\vec y)
 [\DT(\vec x,\vec y)]^2\Phi(\vec y),
 \label{eq:wick-integrals}
\end{align}
and in $I_{\rm tad}$ the three lines are replaced by $\mathcal T(\vec x)\DL(\vec x,\vec y)\mathcal T(\vec y)$,
with $\mathcal T(\vec x)=3\DL(\vec x,\vec x)+(N-1)\DT(\vec x,\vec x)$ the propagators from a point to itself.

The higher orders involve the same vertices, the expanded Jacobian and the insertions of the external fields; in
Ref.~\cite{RibecaLong} their terms are generated automatically from the Feynman rules, and a second time,
independently, by Wick contraction. Ultraviolet
divergences are removed by the mass counterterms of the super-renormalizable theory. The four-point function gives
$\beta$, the momentum derivative of the two-point function gives $\eta$, and the mass insertion gives
$\eta_{\phi^2}$. Their discontinuities are expressed in the renormalized mass and coupling and combined into the RG functions.

In three dimensions the integrals that reduce to radial ones are computed by quadrature in partial waves, and the
others by tropical Monte Carlo sampling~\cite{Borinsky2023} on GPUs: $d_4$ has $\ltCountFourInt$ integrals, which
reduce to $\ltCountFourRadial$ radial integrals and $\ltCountFourSampled$ multi-point integrals, most of which
are sampled in their original form. The four corrections took about 170 GPU-hours on NVIDIA H200 devices and 240 CPU
core-hours, and their checks 3 additional hours on the GPU and 180 on the CPU. The End Matter lists the remaining vertices and the checks of the calculation.

\begin{table}[t]
\caption{\label{table1}
The four corrections of Eq.~\eqref{eq:ratio} for the three RG functions. The uncertainties of $d_2$, $d_3$ and
$d_4$ are numerical; $d_1$ is known to more digits than shown. The values are those of Ref.~\cite{RibecaLong},
which also gives $N=4$ and a second renormalization scheme.}
\begin{ruledtabular}
\setlength{\tabcolsep}{3pt}
\begin{tabular}{ccrrrr}
$f$&$N$&$d_1$&$d_2$&$d_3$&$d_4$\\
\input{generated/tableone}
\end{tabular}
\end{ruledtabular}
\end{table}

\begin{figure*}[t]
\includegraphics[width=\textwidth]{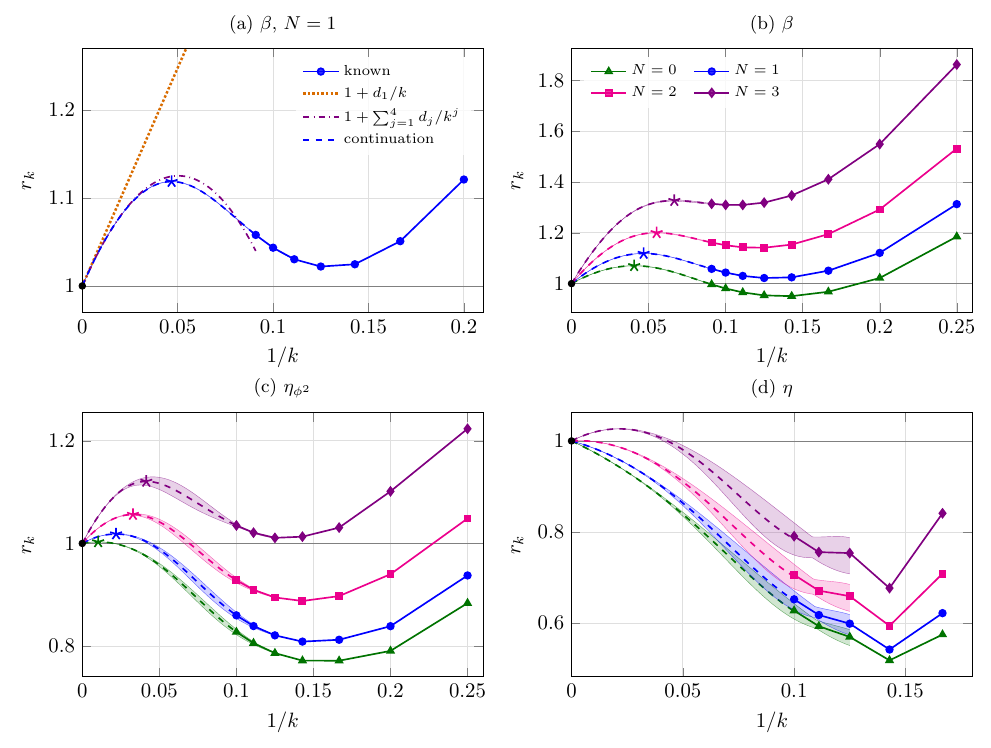}
\caption{Ratios $r_k=f_k/f_k^{\rm lead}$ of the perturbative coefficients to their leading large-order estimates,
against $1/k$; the asymptotic limit is the point $(0,1)$.
(a) $\beta$ at $N=1$: the symbols are the known coefficients; the dotted line is the first correction alone,
$1+d_1/k$, the dash-dotted curve the four corrections alone, $1+\sum_{j=1}^4d_j/k^j$, and the dashed curve the
continuation, with a star at its maximum.
(b) $\beta$, (c) $\eta_{\phi^2}$ and (d) $\eta$, for $N=0$ to $3$: the known coefficients, from $k=4$ [from $k=6$ in
(d)], the continuations (dashed; stars at their maxima in (b) and (c)) and their bands, drawn from the last three
known coefficients on: the most each continuation moves when the last one or two known coefficients are withheld
(End Matter). The bands are not confidence intervals. The uncertainties of the known coefficients
are smaller than the symbols.}
\label{fig:ratios}
\end{figure*}

\textit{Results}---Figure~\ref{fig:ratios} shows the ratios $r_k$ of the known coefficients against $1/k$. Up to
six loops ($k=7$ for $\beta$), the order available since the work of Nickel and
collaborators~\cite{Baker1976,Baker1978}, the ratios of $\beta$ decrease steadily for every $N$
[Fig.~\ref{fig:ratios}(b)], and for $N\geq1$ they appeared to be approaching their limit from above: for $N=1$,
$r_7$ is only $\ltRSevenPct\%$ above 1 [Fig.~\ref{fig:ratios}(a)]. The ten-loop series~\cite{RibecaTenLoop} reverses
this trend. The decrease stops between $k=7$ and $k=10$, depending on $N$, and for $N=1$ and 2 the ratios then move
away from 1: for $N=1$, $r_k$ grows from $\ltREight$ at $k=8$ to $\ltKnownBetaNone$ at $k=11$. The known coefficients
have not yet reached the asymptotic regime.

The corrections of Table~\ref{table1} show why the asymptotic regime is reached so late. For $\beta$ the first correction is positive and
the second negative for every $N$, and neither is small: at $k=11$, in units of the leading estimate, as all the
differences quoted below, $d_1/k$ ranges from $\ltDOneKLow$ to $\ltDOneKHigh$ and $d_2/k^2$ from $\ltDTwoKLow$ to
$\ltDTwoKHigh$. The two cancel at $k_0=|d_2|/d_1$, which lies among the known orders for $N\geq1$ ($k_0=\ltKZeroNone$, $\ltKZeroNtwo$ and $\ltKZeroNthree$ for $N=1$, 2 and 3) and just beyond the last one for $N=0$ ($k_0=\ltKZeroNzero$). Near $k_0$ a coefficient can therefore lie close to its
leading estimate although its corrections are large: for $N=0$, $r_{11}$ differs from 1 by only $\ltLeadLow\%$, where
the first two terms are $\ltDOneKNzero$ and $\ltDTwoKNzero$. Beyond $k_0$ the second term decreases faster than the
first, and their sum rises to a maximum, $d_1^2/(4|d_2|)$ at $k=2k_0$, before it decreases toward zero: the
coefficients move further away from their leading estimate before they approach it.

The third and fourth corrections decide how far this picture can be trusted. For $\beta$ at $N=1$ their terms at
$k=11$ are $\ltTermThree$ and $\ltTermFour$, and the picture stands; at $N=3$ they are $\ltTermThreeNthree$ and
$\ltTermFourNthree$, and the first two corrections alone miss the known coefficient by $\ltTwoMissMax\%$. With all four corrections the expansion reproduces $r_{11}$ to within $\ltWithinPct\%$ for every $N$, whereas the first correction alone misses it by more than $\ltFirstMissPct\%$ [Fig.~\ref{fig:ratios}(a)]. Beyond the known orders, the four-correction expansion reaches a maximum of $\ltMaxFourLow$ to $\ltMaxFourHigh$ for $N=0$ to $3$.

To join this information to the known coefficients, we continue $r_k$ beyond the last known order by keeping the four
corrections and adding $p$ further powers of $1/k$, fixed so that the continuation passes through the last $p$ known
ratios (End Matter). We take the $p$ at which the prediction of the next coefficient settles, $p=\ltLongM$ for
$\beta$ [dashed curves in Figs.~\ref{fig:ratios}(a) and~\ref{fig:ratios}(b)]: the maxima are
$\ltMaxRNzero$, $\ltMaxRNone$, $\ltMaxRNtwo$ and $\ltMaxRNthree$ at $k\simeq\ltMaxKNzero$, $\ltMaxKNone$, $\ltMaxKNtwo$
and $\ltMaxKNthree$, close to those of the corrections alone. The band of a continuation is the most it moves when it
is built without the last one or two known coefficients; for $\beta$ it is nowhere wider than $\ltWidePct\%$ of the
ratio. For $N=1$ the continuation gives the next, eleven-loop coefficient, $f_{12}=\ltCoefTwelveNone$ for $\beta$; its
uncertainty is the band at that order, not the statistical error of a direct calculation, and an eleven-loop
computation would test it. At that order continuations built without the corrections give nearly the same
value, since it is fixed mainly by the known coefficients. Farther out they do not: at $k=\ltFarK$, for $N=1$, the continuation gives $r_{\ltFarK}\simeq\ltWithCorrFar$, changing by at most
$\ltWithCorrPct\%$ when from one to seven further powers of $1/k$ are added after the four corrections. Without the
corrections, fitting only the first two, three or four powers of $1/k$ to the known ratios gives $\ltNoCorrLow$,
$\ltNoCorrMid$ and $\ltNoCorrHigh$.

For $\eta_{\phi^2}$ the first correction is again positive and the second negative, but they cancel later, at
$k_0\simeq\ltKZeroEtaphiNzero$, $\ltKZeroEtaphiNone$, $\ltKZeroEtaphiNtwo$ and $\ltKZeroEtaphiNthree$ for $N=0$ to $3$:
the known coefficients all lie before $k_0$, and for $N=0$, 1 and 2 their ratios are still below 1 at $k=10$. The
maxima of the continuations are later and lower than for $\beta$, from $\ltMaxREtaphiNzero$ at
$k\simeq\ltMaxKEtaphiNzero$ for $N=0$ to $\ltMaxREtaphiNthree$ at $k\simeq\ltMaxKEtaphiNthree$ for $N=3$
[Fig.~\ref{fig:ratios}(c)], and the bands stay within $\ltWideEtaphiPct\%$ of the ratio. For the anomalous dimensions
the third and fourth terms are not small, up to $\ltHighTermMax$ at $k=10$, and the four corrections fall
$\ltEtaphiLow$ to $\ltEtaphiHigh\%$ below the known ratios for $\eta_{\phi^2}$ and $\ltEtaLow$ to $\ltEtaHigh\%$ for
$\eta$. For $\eta$ the picture is less clear: its first two corrections have the same sign for $N=0$ and 1, its known ratios are irregular up to $k\simeq7$ and still alternate about a smooth trend beyond, and its continuations
do not settle as terms are added; we take $p=3$ and fix the continuation by the means of consecutive known ratios,
which removes the alternation (End Matter). Its bands are widest near the last known orders, $\ltWideEtaLow$ to $\ltWideEtaHigh\%$ of the ratio
[Fig.~\ref{fig:ratios}(d)]: whether $\eta$ approaches its leading estimate directly or overshoots it first remains
open.

\textit{Conclusions}---The large-order behavior of the RG functions of the three-dimensional $N$-vector model is now
known with four corrections, and the perturbative series to ten loops. Together they show that ten loops are still
below the orders at which the coefficients approach their asymptotic form, and explain why a coefficient can lie close to its leading estimate while its
corrections are large: large contributions can cancel before they become small. They predict how the approach takes
place, and the next coefficient of $\beta$ with an estimated relative uncertainty of $\ltPredRelLow$ to $\ltPredRelHigh$, depending on $N$. For resummations these results replace
assumptions about the unknown coefficients with computed constraints: the
constants $a$, $b$ and $c$ and the four corrections are conditions that any continuation of the series has to
satisfy. Limitations remain: four corrections do not establish the convergence properties of the expansion
around the instanton, and for the anomalous dimension
$\eta$ the known orders are still outside the asymptotic regime, so that the approach to it remains poorly constrained.
The same expansion can be applied to $\phi^4$ theories with other symmetry groups, whose series are known to the same
order~\cite{RibecaTenLoop}.

\section*{Acknowledgments}

P.R. sincerely thanks his institutions for the generous permission to use their computational infrastructure for this
project. This work was supported by the National Science Foundation through Grant PHY-2513220 (U.D.J.).

\section*{Data Availability}

The data that support the findings of this article are publicly available~\cite{ReBarRepo}.

\section*{AI Use Disclosure}

Under the authors' direction, Claude (Anthropic; models Opus~5 to Fable~5.2) assisted with literature review and
summarization, the derivations, the writing of the programs of Ref.~\cite{ReBarRepo}, which compute the results
and draw the figures, and the numerical analysis. Its output is verified by reproducing results with independent
computational strategies, by comparison with exact results, and by the checks of
Refs.~\cite{RibecaLong,ReBarRepo}, which regenerate the numbers of this Letter from the stored results of the
computations. Claude (Anthropic; Fable~5.2) and ChatGPT (OpenAI; GPT-6 Astra Pro) were used, under the authors'
direction, to draft this Letter. The authors are responsible for all its content and results.

\bibliography{references}

\onecolumngrid%

\clearpage
\twocolumngrid
\raggedbottom
\section*{End Matter}

\textit{Renormalization conditions}---To specify 
the scheme completely, let $\Gamma_2=\Gamma^{(2)}(0)$ and
$\Gamma_4 = \Gamma^{(4)}(0)$ be the bare one-particle-irreducible two- and four-point vertex functions at zero momentum. Moreover consider the bare two-point vertex function with one $\boldsymbol \phi^2/2$ insertion at zero momentum
\begin{equation}
\Gamma_{21}=\left.\frac{\partial\Gamma_2}{\partial m_0^2}\right|_{g_0} \,.
\end{equation}
The renormalization conditions are
\begin{equation}
\begin{gathered}
Z^{-1}=\left.\frac{\partial\Gamma^{(2)}(\vec p)}
{\partial\vec p^{\,2}}\right|_{\vec p=0}\,, \qquad m^2=Z\Gamma_2,\\
g_R=\frac{Z^2\Gamma_4}{m}\,, \qquad
Z_2Z\Gamma_{21}=1.
\end{gathered}
\label{eq:renormalization}
\end{equation}
Thus the bare and renormalized fields obey
$\boldsymbol\phi=Z^{1/2}\boldsymbol\phi_R$. Since $Z$ and $Z_2Z$ depend on $m$ and $g_0$ only through $\ub$, the anomalous dimensions are the functions of $\ub$
\begin{equation}
\begin{split}
\eta(\ub)&=m\,\frac{\partial\ln Z}{\partial m}\bigg|_{g_0}
=\beta(\ub)\,\frac{\dd\ln Z}{\dd\ub},\\
\eta_{\phi^2}(\ub)&=m\,\frac{\partial\ln(Z_2Z)}{\partial m}\bigg|_{g_0}
=\beta(\ub)\,\frac{\dd\ln(Z_2Z)}{\dd\ub}.
\end{split}
\end{equation}
These definitions give the exponent relations stated in the main text and
fix the normalization of every coefficient in Table~\ref{table1}.

\textit{Negative-coupling cut and large-order behavior}---For negative coupling,
the quartic potential is unstable. Continued to the complex plane, each of the
RG functions $f(\bar u)$, i.e. $\beta$, $\eta$ and $\eta_{\phi^2}$, has a cut
along the negative real axis, with discontinuity
$\operatorname{Disc}f(-v)=f(-v+\ii0)-f(-v-\ii0)
=2\ii\operatorname{Im}f(-v+\ii0)$ for $v>0$.
For $k$ above any subtraction order, a dispersion relation gives
\begin{equation}
f_k=\frac{(-1)^{k+1}}{\pi}
\int_0^\infty\frac{\dd v}{v^{k+1}}
\operatorname{Im}f(-v+\ii0).
\label{eq:dispersion}
\end{equation}
At large $k$, the integral selects small $v$, where the instanton dominates~\cite{zinn2021quantum}.
In terms of the amplitude $c_f$ and the exponent $b_f$ of Eq.~\eqref{eq:ratio},
its contribution is
\begin{equation}
\begin{aligned}
\operatorname{Im}f(-v+\ii0)&\sim
-\pi c_f(av)^{-b_f-1}\ee^{-1/(av)}\\
&\quad\times\left[1+\sum_{j=1}^{4}D_j(av)^j+O(v^5)\right].
\end{aligned}
\label{eq:discontinuity}
\end{equation}
Substituting into Eq.~\eqref{eq:dispersion} and changing the variable to $t=1/(av)$ produces
$\Gamma(k+b_f+1-j)$ for the term with $j$ extra powers of $v$; each power of $v$ in the discontinuity gives one power of $1/k$ in Eq.~\eqref{eq:ratio}. The expansion around the instanton gives $\operatorname{Im}f$ as a function of the bare coupling $g_0$. The bare coupling is known perturbatively in terms of the renormalized one, from the renormalization conditions~\eqref{eq:renormalization}, and this relation must be inserted in Eq.~\eqref{eq:discontinuity} before the $d_j$ in Eq.~\eqref{eq:ratio} are identified~\cite{RibecaLong}.

\textit{Leading terms and the corrections $d_j$}---In the conventions of Eqs.~\eqref{eq:action}
and~\eqref{eq:coupling}, the leading terms of Eq.~\eqref{eq:ratio} are
\begin{subequations}\label{eq:explicit-leading}
\begin{align}
\beta_k^{\rm lead}&=c_\beta(-a)^k\Gamma(k+4+N/2),\\
(\eta_{\phi^2})_k^{\rm lead}
&=c_{\eta_{\phi^2}}(-a)^k\Gamma(k+4+N/2),\\
\eta_k^{\rm lead}&=c_\eta(-a)^k\Gamma(k+3+N/2).
\end{align}
\end{subequations}
Table~\ref{table:leading} lists the constant $a$ and the amplitudes $c_f$. They are positive, so that the factor $(-a)^k$ gives the alternating sign of the coefficients.

\begin{table}[!ht]
\caption{\label{table:leading}The large-order scale $a=8\pi/[(N+8)A]$ and the leading amplitudes $c_f$ of
Eq.~\eqref{eq:explicit-leading}.}
\begin{ruledtabular}
\footnotesize\setlength{\tabcolsep}{3pt}
\begin{tabular}{crrrr}
$N$&$a$&$c_\beta$&$c_{\eta_{\phi^2}}$&$c_\eta$\\
\input{generated/tabletwo}
\end{tabular}
\end{ruledtabular}
\end{table}
The $d_j$ follow from the coefficients $D_j$ of the imaginary part. The term with $D_j$ in
Eq.~\eqref{eq:discontinuity} gives $c_f(-a)^kD_j\Gamma(k+b_f+1-j)$, and relative to the leading term it is
$D_j\Gamma(k+b+1-j)/\Gamma(k+b+1)=D_j/[(k+b)(k+b-1)\cdots(k+b+1-j)]$. Expanding these ratios in $1/k$ and
collecting the powers of $1/k$ gives
\begin{equation}
\begin{aligned}
d_1&=D_1,\qquad d_2=D_2-bD_1,\\
d_3&=D_3-(2b-1)D_2+b^2D_1,\\
d_4&=D_4-3(b-1)D_3+(3b^2-3b+1)D_2-b^3D_1.
\end{aligned}
\label{eq:d-from-D}
\end{equation}

\textit{Interaction vertices}---The ordinary 
interaction terms in the fluctuation action are
$-\sqrt{s}\mathcal V_3-s\mathcal V_4/4$, with $\mathcal V_3=\int\dd^3 x\,\Phi\,\ell(\ell^2+\boldsymbol\tau^2)$ and
$\mathcal V_4=\int\dd^3 x\,(\ell^2+\boldsymbol\tau^2)^2$.
There are also the mass-counterterm contribution
$\tfrac12\delta m^2\int\dd^3 x\,\boldsymbol\phi^2$ and
$-\ln(J/J_0)$ from the collective-coordinate Jacobian, normalized to its
leading value $J_0$. Expanding these terms generates further vertices. %
In three dimensions only the tadpole and zero-momentum sunset subgraphs
require ultraviolet mass subtractions. Their coefficients and all Jacobian
kernels are given in Ref.~\cite{RibecaLong}.

\textit{Continuation beyond the known orders}---To join the known coefficients to the asymptotic form, a
continuation keeps the normalization and the four calculated corrections fixed and adds $p$ further inverse
powers of the order $k$,
\begin{equation}
r_k^{(p)}=1+\sum_{j=1}^{4}\frac{d_j}{k^j}+\sum_{j=5}^{4+p}\frac{e_j}{k^j}.
\label{eq:continuation}
\end{equation}
Only the $p$ coefficients $e_j$ are fitted, by requiring that the continuation reproduces the last $p$ known
ratios. If $k_{\max}$ is the last known order, the $p$ linear matching equations are
\begin{equation}
\sum_{j=5}^{4+p}\frac{e_j}{k_i^j}=r_{k_i}-1-\sum_{j=1}^{4}\frac{d_j}{k_i^j},
\label{eq:matching}
\end{equation}
with $k_i=k_{\max}-p+i$, $i=1,\ldots,p$.

For $\beta$ and $\eta_{\phi^2}$ the estimate of the next coefficient settles as $p$ grows; we choose the first
$p$ at which its last change is smaller than twice the error propagated from the known coefficients
($p=\ltLongM$ for $\beta$ at every $N$; $p={}$\ltEtaphiM\ for $\eta_{\phi^2}$ at $N=0$ to $3$). For $\eta$ the estimates do not settle. Since its known ratios oscillate about a smooth trend, we take $p=3$ and replace Eq.~\eqref{eq:matching} by the matching of the means of consecutive ratios, $[r^{(p)}_k+r^{(p)}_{k+1}]/2=(r_k+r_{k+1})/2$, for the last $p$ pairs of known orders.

The band of a continuation measures its stability against the removal of known coefficients: it is the
continuation plus or minus the largest change it undergoes when it is built without the last known coefficient,
or without the last two, with the same $p$ or with as many terms as the remaining orders allow. It is drawn from
the order $k_{\max}-2$ on. The bands of $\beta$ and $\eta_{\phi^2}$ are nowhere wider than $\ltWidePct\%$ and
$\ltWideEtaphiPct\%$ of the ratio; those of $\eta$ reach $\ltWideEtaLow$ to $\ltWideEtaHigh\%$ for $N=0$ to $3$, near
the last known orders. The bands are not confidence intervals; the continuations were also tested on the exact
coefficients of the one-dimensional oscillator~\cite{RibecaLong}. For $\beta$ the next coefficient is
$r_{12}=\ltRTwelveNzero$, $\ltRTwelveNone$, $\ltRTwelveNtwo$ and $\ltRTwelveNthree$ for $N=0$ to $3$, with the band at that order as its uncertainty.

\textit{Checks}---The assembly of the expansion and its conversion to the RG functions reproduce the exact
corrections where they are known: in zero dimensions exactly, as rational numbers, and for the one-dimensional
model, from its perturbative series, to about $10^{-15}$~\cite{RibecaLong}. The first correction was also computed
independently, with a spectral representation of the propagators on an exponential radial
grid~\cite{SalomonsonOster1989a,SalomonsonOster1989b}: the two calculations agree to $4\times10^{-9}$ or better for
all three functions, and the determinants of the amplitudes $c_f$, obtained by two independent implementations,
agree to 12 digits. The third correction was sampled twice and takes the same value, within its errors, in four
gauges of the translational collective coordinates, that is, with four alternative constraints that separate the
position of the instanton from its fluctuations; the fourth was computed once in full, with independent samples of
part of its multi-point integrals.

\end{document}

%% file: generated/values.tex
\newcommand*{\ltWithinPct}{2}
\newcommand*{\ltFirstMissPct}{30}
\newcommand*{\ltMaxKLow}{15}
\newcommand*{\ltMaxKHigh}{25}
\newcommand*{\ltAction}{18.8972513025\ldots}
\newcommand*{\ltCountFourInt}{111\,370}
\newcommand*{\ltCountFourRadial}{30\,439}
\newcommand*{\ltCountFourSampled}{63\,143}
\newcommand*{\ltDOneKLow}{0.30}
\newcommand*{\ltDOneKHigh}{0.91}
\newcommand*{\ltTermThree}{+0.0070(2)}
\newcommand*{\ltTermFour}{-0.012(2)}
\newcommand*{\ltKnownBetaNone}{1.058}
\newcommand*{\ltLeadLow}{0.3}
\newcommand*{\ltTermThreeNthree}{-0.14}
\newcommand*{\ltTermFourNthree}{+0.07}
\newcommand*{\ltTwoMissMax}{6}
\newcommand*{\ltHighTermMax}{0.12}
\newcommand*{\ltEtaphiLow}{4}
\newcommand*{\ltEtaphiHigh}{6}
\newcommand*{\ltEtaLow}{6}
\newcommand*{\ltEtaHigh}{10}
\newcommand*{\ltMaxRNzero}{1.07}
\newcommand*{\ltMaxKNzero}{25}
\newcommand*{\ltMaxRNone}{1.12}
\newcommand*{\ltMaxKNone}{21}
\newcommand*{\ltMaxRNtwo}{1.20}
\newcommand*{\ltMaxKNtwo}{18}
\newcommand*{\ltMaxRNthree}{1.33}
\newcommand*{\ltMaxKNthree}{15}
\newcommand*{\ltRTwelveNzero}{1.0119(4)}
\newcommand*{\ltRTwelveNone}{1.0717(3)}
\newcommand*{\ltRTwelveNtwo}{1.172(2)}
\newcommand*{\ltRTwelveNthree}{1.319(3)}
\newcommand*{\ltCoefTwelveNone}{24.102(6)}
\newcommand*{\ltLongM}{6}
\newcommand*{\ltEtaphiM}{6, 6, 7 and 8}
\newcommand*{\ltPredRelLow}{2\times10^{-4}}
\newcommand*{\ltPredRelHigh}{2\times10^{-3}}
\newcommand*{\ltWidePct}{1}
\newcommand*{\ltWideEtaphiPct}{3}
\newcommand*{\ltWideEtaLow}{6}
\newcommand*{\ltWideEtaHigh}{11}
\newcommand*{\ltRSevenPct}{2.5}
\newcommand*{\ltREight}{1.022}
\newcommand*{\ltDTwoKLow}{-0.32}
\newcommand*{\ltDTwoKHigh}{-0.54}
\newcommand*{\ltKZeroNzero}{11.5}
\newcommand*{\ltKZeroNone}{9.9}
\newcommand*{\ltKZeroNtwo}{8.2}
\newcommand*{\ltKZeroNthree}{6.5}
\newcommand*{\ltDOneKNzero}{+0.30}
\newcommand*{\ltDTwoKNzero}{-0.32}
\newcommand*{\ltMaxFourLow}{1.07}
\newcommand*{\ltMaxFourHigh}{1.35}
\newcommand*{\ltFarK}{30}
\newcommand*{\ltNoCorrLow}{1.06}
\newcommand*{\ltNoCorrMid}{1.11}
\newcommand*{\ltNoCorrHigh}{1.14}
\newcommand*{\ltWithCorrFar}{1.109}
\newcommand*{\ltWithCorrPct}{0.2}
\newcommand*{\ltKZeroEtaphiNzero}{50}
\newcommand*{\ltKZeroEtaphiNone}{24}
\newcommand*{\ltKZeroEtaphiNtwo}{16}
\newcommand*{\ltKZeroEtaphiNthree}{12}
\newcommand*{\ltMaxREtaphiNzero}{1.003}
\newcommand*{\ltMaxKEtaphiNzero}{97}
\newcommand*{\ltMaxREtaphiNthree}{1.12}
\newcommand*{\ltMaxKEtaphiNthree}{24}

%% file: generated/tableone.tex
$\beta$&0&$3.3527$&$-38.452(4)$&$19.8(3)$&$-300(40)$\\
&1&$4.9548$&$-49.068(4)$&$9.3(2)$&$-180(30)$\\
&2&$7.1918$&$-59.050(4)$&$-46.7(3)$&$230(30)$\\
&3&$10.0635$&$-65.728(4)$&$-181.8(3)$&$1090(40)$\\
\hline
$\eta_{\phi^2}$&0&$0.5768$&$-28.830(4)$&$65.9(2)$&$-480(30)$\\
&1&$1.6828$&$-39.955(4)$&$100.0(2)$&$-610(20)$\\
&2&$3.4235$&$-53.357(4)$&$119.1(2)$&$-570(30)$\\
&3&$5.7990$&$-67.310(4)$&$94.1(3)$&$-140(40)$\\
\hline
$\eta$&0&$-2.2630$&$-19.143(4)$&$30.5(5)$&$-500(200)$\\
&1&$-1.3061$&$-29.920(4)$&$68.6(4)$&$-700(200)$\\
&2&$0.2856$&$-44.462(4)$&$105.1(5)$&$-800(200)$\\
&3&$2.5121$&$-61.330(4)$&$115.3(7)$&$-600(200)$

%% file: generated/tabletwo.tex
0&0.16624601&0.085482406&0.010105762&0.0028833705\\
1&0.14777423&0.039958935&0.0062986135&0.0017971170\\
2&0.13299681&0.016300407&0.0030832642&0.00087971530\\
3&0.12090619&0.0059602677&0.0012811365&0.00036553317